\documentclass[namedreferences,hyperref,optionalrh,noid]{sphlike}
\usepackage{graphicx}        
\usepackage{color}           
\usepackage{breakurl}                         
\newcommand{\revone}{}

\newcommand{\journalreference}{{Universe, Volume 10, id.364 (2024)}}
\newcommand{\pubdoi}{10.3390/universe10090364}

\newcommand{\Smax}{S_{\mbox{\scriptsize max}}}
\newcommand{\sumS}{\sum S}
\newcommand{\vc}[1]{\mbox{\bf #1}}
\newcommand{\pdv}[2]{\frac{\partial #1}{\partial #2}}
\newcommand{\ppd}[2]{\frac{\partial^2 #1}{\partial {#2}^2}}
\newcommand{\erf}{\mbox{erf}\,}

\newcommand{\citen}[1]{\citeauthor{#1} \citeyear{#1}}

\begin{document}

\begin{frontmatter}

\title{Predicting solar cycles with a parametric time series model}

%
\author[addressref={aff1},corref,email={k.petrovay@astro.elte.hu}]{\fnm{Kristof }\snm{Petrovay}\orcid{0000-0002-1714-2027}}

%
\runningauthor{Petrovay}
\runningtitle{Predicting solar cycles with a parametric time series model}

\address[id=aff1]{Dept.~of Astronomy, Institute of Physics and Astronomy,
ELTE E\"otv\"os Lor\'and University, Budapest, Hungary}

\begin{abstract}
The objective of this paper is to reproduce and predict the
series of solar cycle amplitudes by a simple time series model that
takes into account the variable time scale of the Gleissberg
oscillation and the absence of clear evidence for odd-even alternation
prior to Solar Cycle 9 (SC9). It is demonstrated that the Gleissberg
oscillation can be quite satisfactorily modelled as a sinusoidal
variation of constant amplitude with a period increasing linearly with
time. Subtracting this model from the actual cycle amplitudes, a clear
even--odd alternating pattern is discerned in the time series of the
residuals since SC9. For this period of time, the mean value of the
residuals for odd-numbered cycles is shown to exceed the value for
even-numbered cycles by more than $4\sigma$, providing the clearest
evidence yet for a persistent odd--even--odd alternation in cycle
amplitudes. Random deviations from these means are less than half the
standard deviation of the raw cycle amplitude time series for the same
period, which allows to use these regularities for solar cycle
prediction with substantially better confidence than the simple
climatological average. Predicted cycle amplitudes are found to be
robust against the addition or omission of some data points from the
input set and the method correctly hindcasts SC23 and SC24. The
potential physical background of the regularities is also discussed.
Our predictions for the amplitudes of SC25, SC26 and SC27 are $155.8
\pm 20.7$, $96.9 \pm 25.1$ and $140.8 \pm 20.7$, respectively. This
would suggest that SC26 will be even lower than SC24 was, making it
the weakest cycle since the Dalton Minimum.
\end{abstract}

%

\end{frontmatter} 


\section{Introduction}

Regularities in the long-term variation of solar activity have long
been sought and found. A 22-year cyclicity evident in the frequently
observed alternation of the amplitudes of subsequent cycles was noted
early on (see \citen{Ludendorff1931}). In 1939 
\cite{Gleissberg:cycle} called attention to an oscillatory signal with
a period of about eight solar cycles. Terrestrial proxy records
indicate the existence of even longer periodicities in solar activity
\citep{Beer_:SSR,Usoskin:LRSP2}.

Attempts to exploit these oscillatory variations for solar cycle
prediction have, however, not met with much success
\citep{Petrovay:LRSP2}. The underlying cause of this, as already
recognized by Gleissberg \citep{Gleissberg1939profile}, is that
apparent periodicities found by harmonic analysis may vary or vanish 
with time, and depend on the reference period of time for which they
are derived. Specifically, the odd-even alternation may have been
absent and/or gone through a phase jump during and before the Dalton
Minimum \citep{Mursula_:evenodd}, while the time scale of the
Gleissberg oscillation has been shown to be steadily increasing since
the 18th century \citep{FDE2007:Gleissberg,Kollath_Olah:2}. As these
shorter time scale variations are the most relevant for cycle
prediction, precursor methods and physical model-based approaches have
largely superseded time series methods in the field.

In this paper a new attempt is made at reproducing and predicting the
series of solar cycle amplitudes by a simple model that takes into
account the variable time scale of the Gleissberg oscillation and the
absence of clear evidence for odd-even alternation prior to Solar
Cycle 9 (SC9). Random deviations from this model are found to be less
than half the standard deviation of the raw cycle amplitude time
series for the same period, which allows to use these regularities for
solar cycle prediction with substantially better confidence than the
simple climatological average.

After briefly presenting our input data and methods in Section~2,
Section~3 details the analysis and its results. Possible physical
significance of these findings is discussed in Section~4, and
Section~5 concludes the paper.


\section{Data and methods}

International sunspot numbers (version 2) provided by World Data
Center for Sunspot Index and Long-term Solar Observations (WDC-SILSO)
of the Solar Influences Data Analysis Center (SIDC) at the Royal
Observatory of Belgium were used for this study {\revone \citep{silso}}. 
Following
general practice in solar physics, cycle maxima were defined by the
maxima of the 13-month smoothed value of the international sunspot
number, $\Smax$. Integrated cycle amplitudes $\sumS$ were calculated
as the sum of the yearly mean total sunspot numbers during a cycle,
with the minimum years  counted to the incipient cycle.

Nonlinear parameter fitting was performed with the
Levenberg--Marquardt algorithm, as implemented in Python's {\tt
scipy.optimize.curve\_fit} function.

\section{Analysis and results}

Following the standard approach since Gleissberg's work
\citep{Gleissberg:12221,Tripathi2021}, for the study of
centennial-scale variations in the amplitude of solar activity
shorter variations are filtered out by taking a boxcar average of
cycle amplitudes with weights 12221. The amplitude of cycle $n$
filtered is then given by

\begin{equation}
\langle \Smax\rangle^{(n)} = \frac 18\left( \Smax^{(n-2)}
+2\Smax^{(n-1)} +2\Smax^{(n)}  +2\Smax^{(n+1)} +\Smax^{(n+2)}\right) .
\label{eq:12221}
\end{equation}

\begin{figure}[H]
\includegraphics[width=14cm]{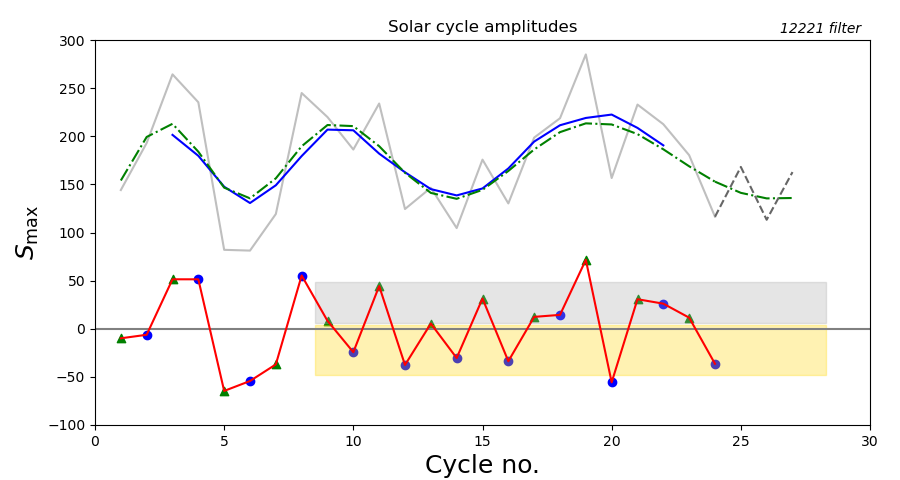}
\caption{Solar cycle maximum amplitudes. The raw maximum amplitudes are
shown in light grey; 12221 filtered values in blue. An analytic fit
with a sinusoidal variation of linearly increasing period is shown by
the green dash-dotted line. Residuals obtained by subtracting the fit
from the raw data are displayed in red in the lower part of the
figure.
From SC9 a systematic shift between odd-numbered (green triangles) and
even-numbered (blue dots) cycles is clearly visible; bands of width
$\pm 1\sigma$ around the respective mean values of the residuals for
odd and even cycles are shown in grey and gold, respectively. The
dashed extension of the light grey curve presents the prediction of
upcoming sunspot cycles based on these regularities. 
\label{fig:Smax_forec_12221}
}
\end{figure}  

This smoothed variation is here fitted with a sinusoidal of constant
amplitude and linearly increasing period, i.e. 
\begin{equation}
S_{\mbox{\scriptsize fit}} = S_0+ S_1 \sin(2\pi(n-\phi_0)/P)  \quad \mbox{with} \quad
P=c_0+c_1 n .
\label{eq:linmodel}
\end{equation}
The best fit is displayed in Figure~\ref{fig:Smax_forec_12221} in green
dash-dots. With a mean error (relative to the curve amplitude)
of $\sim 7$\% only, the fit is quite convincing {\revone
($\chi^2=4.1$, $p=0.997$). A fit with a constant period ($S_1=0$),
in contrast, leads to a mean error of 18\,\% with $\chi^2=23.01$, and
a $p$ value of 0.114 only.} (Note that an exponentially increasing
period was also tested but the fit was found to be inferior to the
linear case.)

Subtracting the fitted values from the raw, unsmoothed cycle
amplitudes results in the residuals plotted in red in the lower part
of the figure. A characteristic, persistent zig-zag pattern of
alternating amplitudes is apparent, especially starting from SC9.
Prior  to that time issues arise with coverage and homogeneity of
observations as well as with the atypical behaviour of the Sun itself
around the Dalton minimum \citep{AMJ2019,Usoskin_:lostcycle}, so here
we will focus on cycles starting from SC9. The mean value of the
residual for odd and even cycles in this period are $26.9\pm 7.5$ and
$-22.2\pm 9.2$, respectively, which yields a $4\sigma$ difference.
This is the strongest statistical evidence yet for a systematic
difference between even and odd cycle amplitudes, made possible by the
subtraction of the linearly lengthening Gleissberg oscillation.

For individual cycles the residual amplitudes scatter around the mean
with a standard deviation of 21.205 and 26.061 for odd and even
cycles, respectively. This is a factor of two improvement relative to
the scatter of 47.233 shown by all cycles around the climatological
average amplitude for the same period. Hence, adding the mean value
of the residual corresponding to the odd/even cycle number to our model,
equation~\ref{eq:linmodel}, for the Gleissberg oscillation offers a
way to predict the amplitudes of solar cycle with a substantially
better precision than simple climatology. These predictions are shown
by the dashed line in Figure~\ref{fig:Smax_forec_12221} and subsequent
figures.

\begin{figure}[H]
\includegraphics[width=14cm]{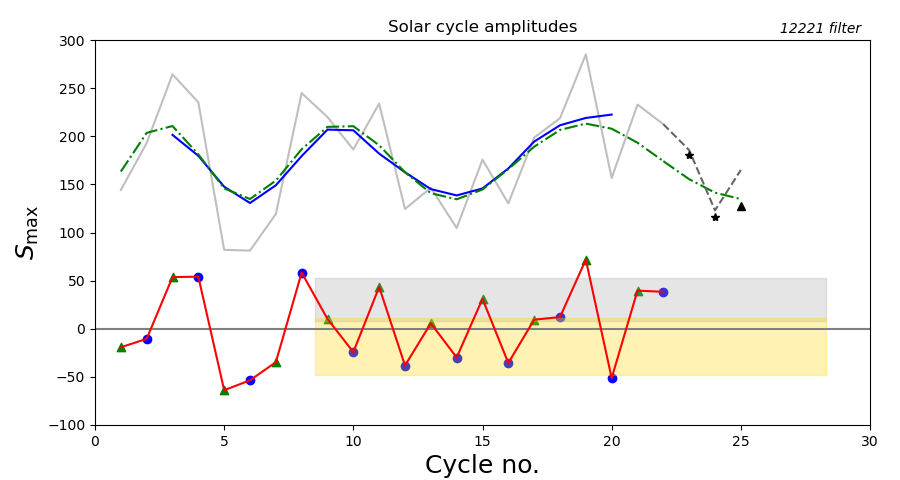}
\caption{Same as Fig.~1, considering data up to SC22 only. Astersisks
mark the observed maximum amplitudes of SC23 and SC24 while the black
triangle is the current lower estimate for SC25, to be compared with
the predictions. 
\label{fig:Smax_hind_12221}}
\end{figure}  

As the procedure involves a nonlinear parameter optimization routine,
the question may arise how stable is it against adding or omitting a few
data points. To test this, in Figure~\ref{fig:Smax_hind_12221} we present
a ``hindcast'' produced using data up to SC22 only. This results in a
``postdiction'' for SC23 and SC24. The predicted values are $185.6 \pm
22.2$
and $123.0 \pm 29.5$, which compare favourably with the observed values of
180.3 and 116.4, respectively.

\begin{figure}[H]
\includegraphics[width=14cm]{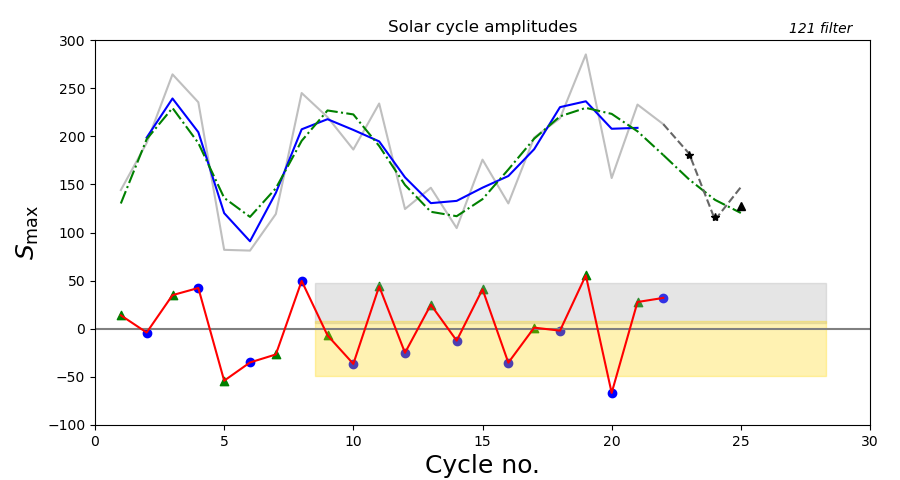}
\caption{Same as Fig.~2, with a 121 filter used for the smoothing. .
\label{fig:Smax_hind_121}}
\end{figure}  

A disadvantage of the 12221 filtering is that it lags the most recent
cycle by 2 cycles. A 121 filter of the form
\begin{equation}
\langle \Smax\rangle^{(n)} = \frac 14\left( \Smax^{(n-1)} +2\Smax^{(n)}
  +\Smax^{(n+1)} \right) .
\label{eq:121}
\end{equation}
is expected to give more weight to the recent variation in solar
activity, potentially leading to improved predictions. Indeed, a
hindcast using 121 filtering (Figure~\ref{fig:Smax_hind_121}) leads to
further improved postdictions for SC23 and SC24, at 181.9 and 113.1,
respectively.

\begin{figure}[H]
\includegraphics[width=14cm]{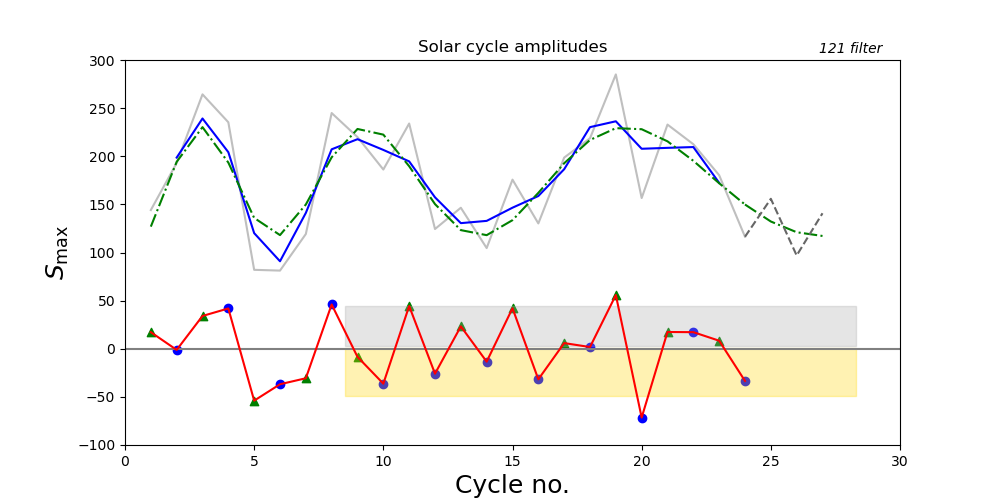}
\caption{Same as Fig.~1, with a 121 filter used for the smoothing. 
\label{fig:Smax_forec_121}}
\end{figure}  

Prompted by this improvement, for our ``official'' forecast we use all
data available up to SC24 and a 121 filtering
(Figure~\ref{fig:Smax_forec_121}). Parameters for the optimized fit
are $S_0=173.7$, $S_1=56.56$, $\phi_0=1.718$, $c_0=4.443$,
$c_1=0.176$. Odd (even) cycles scatter around a value offset by +23.6
(-24.2) relative to this fit with a standard deviation of 20.7 (25.1).

The resulting predictions for SC25,
SC26 and SC27 are $155.8 \pm 20.7$, $96.9 \pm 25.1$ and $140.8 \pm
20.7$, respectively. This would suggest that SC26 will be even lower
than SC24 was, making it the weakest cycle since the Dalton Minimum.

\begin{table}[h]
\caption{Predictions for solar cycles from different choices of input
data and smoothing. Bold numbers denote preferred values. Numbers in
italics are input values. All numbers were rounded to integers for
brevity.}
\label{table:pred}
\begin{tabular}{ccccccccc}
&&&\\
\hline
&&&\\
{\bf Input data} & {\bf Last cycle} & {\bf Filter} &
\multicolumn{6}{c}{{\bf Predictions}}\\
& {\bf in input} & {\bf }  & {\bf SC23} &
{\bf SC24} & {\bf SC25} & {\bf SC26} & {\bf SC27} &
{\bf SC28} \\
&&&\\
\hline
&&&\\
$\Smax$ & 22 & 121   & $182 \pm 21$ & $113 \pm 29$ & $147 \pm 21$ & & & \\
$\Smax$ & 24 & 121   & \it 180 & \it 116 & $\mathbf{156 \pm 21}$ & $\mathbf{97 \pm 25}$ & $\mathbf{141 \pm 21}$ & \\
$\Smax$ & 25 & 121   & \it 180 & \it 116 & \it 127 & $95 \pm 20$ & $141 \pm 25$ & $98 \pm 20$ \\
$\Smax$ & 22 & 12221 & $186 \pm 22$ & $123 \pm 29$ & $165 \pm 22$ & & & \\
$\Smax$ & 24 & 12221 & \it 180 & \it 116 & $ 168 \pm 21$ & $113 \pm 26$ & $163 \pm 21$ & \\
$\Smax$ & 25 & 12221 & \it 180 & \it 116 & \it 127 & $114 \pm 21$ & $162 \pm 26$ & $118 \pm 21$ \\
&&&\\
\hline
&&&\\
$\sumS$ & 22 & 121   & $961 \pm 50$ & $701 \pm 89$ & $762 \pm 50$ & & & \\
$\sumS$ & 24 & 121   & \it 1020 & \it 544 & $\mathbf{803 \pm 49}$ & $\mathbf{555 \pm 102}$ & $\mathbf{695 \pm 49}$ & \\
$\sumS$ & 25 & 121   & \it 1020 & \it 544 & \it 700 & $536 \pm 49$ & $685 \pm 99$ & $515 \pm 49$ \\
$\sumS$ & 22 & 12221 & $911 \pm 83$ & $686 \pm 118$ & $795 \pm 83$ & & &  \\
$\sumS$ & 24 & 12221 & \it 1020 & \it 544 & $844 \pm 72$ & $618 \pm 118$ & $789 \pm 72$ & \\
$\sumS$ & 25 & 12221 & \it 1020 & \it 544 & \it 700 & $618 \pm 72$ & $789 \pm 118$ & $621 \pm
72$ \\
&&&\\
\hline
&&&\\
\end{tabular}
\end{table}

Current predictions for SC25  by SILSO and the SWPC tend to fall below
our prediction here: they typically fall in the range 128--154,
{\revone though the full range covered extends from 100 to 171
\citep{refcit1,refcit2,refcit3,refcit4,refcit5}}. Should this cycle
indeed prove to be a negative fluke exceeding $1\sigma$, how would
that impact on the further predictions for the forthcoming cycles? To
test this, we also compute fiducial forecasts including fiducial data
for SC25, assuming that its amplitude will not exceed the current
lower limit of 127.1 (reached in November 2023). The outcome from our
various models is summarized in Table~\ref{table:pred}. It is apparent
that predictions are quite robust against minor changes in the input
data set, leaving our above conclusion about SC26 intact. The use of a
12221 filter invariably leads to somewhat higher predictions, but
still within the $1\sigma$ limit.

\begin{figure}[H]
\includegraphics[width=14cm]{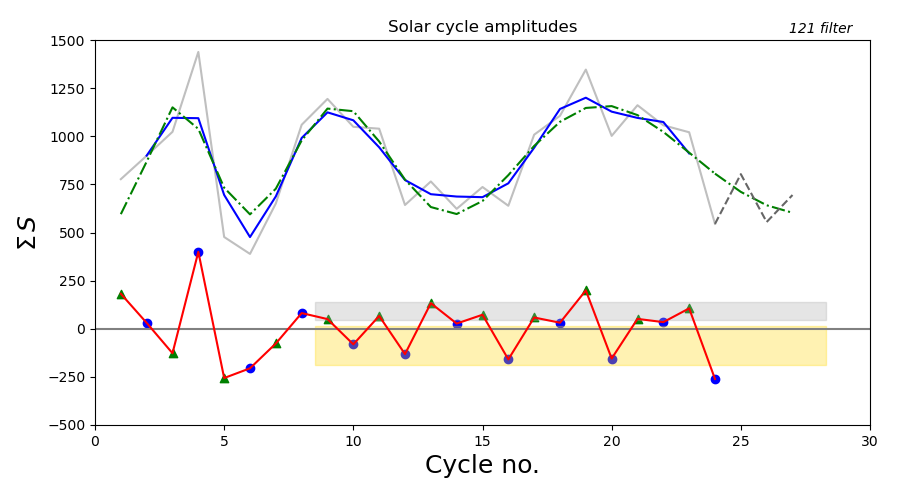}
\caption{Same as Fig.~4, for integrated sunspot areas. 
\label{fig:sumS_forec_121}}
\end{figure}  

Beside their maximum amplitude, another measure of solar cycles is
their integrated sunspot area, i.e. the sum of annual mean sunspot
numbers $\sumS$ during their whole duration (area under the curve).
Indeed, the odd--even alternation is often seen more pregnantly in
these data \citep{Mursula_:evenodd,Nagovitsyn2024}. Repeating the
fitting exercises outlined above for $\sumS$, our findings are
similar. An example case is shown in Figure~\ref{fig:sumS_forec_121}.
While the  results of the ``hindcast'' test (see
Table~\ref{table:pred}) are somewhat less convincing in the $\sumS$
data, the odd--even alternation is now even more consistently seen in
the residuals, without a single exception since SC9.

\section{Discussion}

The convincing forecasting performance of the simple time series model
presented above, based on a combination of a secular oscillation with
linearly increasing amplitude and an odd--even alternation calls for a
theoretical interpretation. 

\subsection{Gleissberg oscillation}

In oscillatory phenomena like the solar dynamo, long period secondary
oscillations often arise as a beat period due to a second base period.
As the beat frequency equals the difference of the base frequencies, a
century-scale oscillation might be interpreted as the beat of two base
periods separated by $\sim 1$ year. E.g. two base cycle periods of
10.5 and 11.5 years would yield a beat period of 10 cycles,
comparable to the Gleissberg cycle.

In the currently prevailing Babcock--Leighton type dynamo models the
cycle period is determined by the speed of the meridional flow, which
is most commonly assumed to be single-celled. In such a situation, two
different base periods can only be present if the meridional flow
amplitude differs between the Northern and Southern hemispheres.
Furthermore, if hemispheric coupling reduces this flow difference, the
two periods will approach each other and the beat period will
increase. A simple(-minded?) explanation for the linearly lengthening
Gleissberg oscillation would then assume a $\sim 20\%$ initial
difference in the meridional flow in the early 18th century, gradually
reduced in the subsequent three centuries. One may speculate that this
initial hemispheric asymmetry at the end of the Maunder Minimum could
potentially be related to the extreme hemispheric asymmetry of the
(low) solar activity during the Maunder Minimum, when nearly all
sunspots were observed on the Southern hemisphere.

The coupling between the meridional circulation cells in the two 
hemispheres occurs via the turbulent viscous stress in the equatorial
plane. For simplicity let us ignore the details of the meridional flow
pattern and assume simply that the momentum density $p\equiv|\rho \vc v|$ is
initially constant throughout the volume of each hemisphere, with a
jump across the equator. As the equatorial stress is $\nu
\partial p/\partial x$, where $\nu$ is the turbulent viscosity and $x$ the
latitudinal coordinate, the problem is simplified to solving a 1D diffusion
equation
\begin{equation}
\pdv pt = \nu \ppd p{x^2}
\end{equation}
with a step function initial condition
\begin{equation}
p (x,0) = \left\{ 
\begin{array}{cc}
p_0 + \Delta p & x>0 \\
p_0 & x=0 \\
p_0 - \Delta p & x<0
\end{array}
\right.
\end{equation}

The solution reads
\begin{equation}
p(x,t) = p_0 + {\Delta p}/2 \, \erf [ x/(4\nu t)^{1/2}]
\end{equation}

\begin{figure}[H]
\includegraphics[width=14cm]{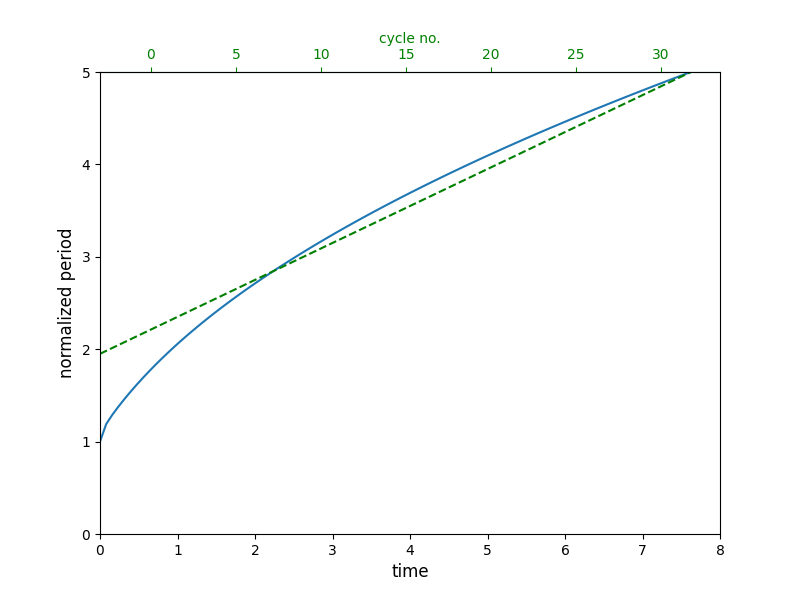}
\caption{Normalized beat period (blue solid) against nondimensional
time for the 1D interhemispheric relaxation. The cycle numbering at
the top axis assumes a turbulent viscosity $\nu=80\,$km$^2/$s. The
green dashed line is equation~\ref{eq:linmodel} with our best fit parameters.
\label{fig:beatperiod}}
\end{figure}  

Within the finite volume of the convective zone, of horizontal extent
$\sim R$, where $R$ is the solar radius, the hemispheric meridional
flow momentum excess/deficit can then be estimated as 
\begin{equation}
D = \int_0^R [p(x,t)-p_0] \, dx 
\end{equation}
Using $R$ as unit of length and $R^2/4\nu$ as unit of time, the
integral evaluates to 
\begin{equation}
\frac{2D}{\Delta p} = \int_0^1 \erf(x t^{-1/2}) \, dx = 
\erf(t^{-1/2}) - (t/\pi)^{1/2} e^{-1/t} ( e^{1/t} - 1 )
\end{equation}
As the difference in flow amplitude scales with $D$, so does the
difference in the frequency of the dynamo cycles. Hence the beat
period will scale with the inverse of $D$. This function is plotted in
Figure~\ref{fig:beatperiod}. Note that our time unit translates to
\begin{equation}
R^2/4\nu \simeq \left( \frac\nu{100\,\mbox{km}^2/\mbox{s}}\right)^{-1}
\times 40 \mbox{ year.}
\end{equation}

It is apparent from the figure that, when normalized to a similar
level, the predicted variation of the beat period is comparable to the
observed Gleissberg variation for a turbulent viscosity value of 
$\nu=80\,$km$^2/$s, considered realistic in the solar convective zone.
These findings then suggest that the cause of the Gleissberg
oscillation with a nearly linearly increasing period is the still
ongoing inter-hemispheric relaxation of the meridional circulation as
a closing act of the Maunder Minimum or of the entire Sp\"orer
episode.

A number of caveats are in order regarding the scenario outlined
above.

First: in contrast to the angular momentum (momentum of the rotational
flow), the momentum of the meridional circulation is not conserved.
Hence, boundary stresses are not the only factor in its variation.
The main internal generation terms involve nondiagonal terms in the
Reynolds stress tensor. As the amplitude of these terms is expected to
remain below the amplitude of the diagonal terms in most of the
convective zone, their neglect in our rough calculation above may be
acceptable to a first approximation.

Second: observations show major spatio-temporal fluctuations in the
meridional flow on timescales of a few months. This, however,
plausibly involves an internal reorganization of the flow pattern
only, without a significant change in the total momentum of the flow
integrated over a hemisphere, again leaving the main conclusion above
intact.

Finally, the underlying concept of a beat of two oscillations assumes
that the two hemispheres behave as independent oscillators with two
different periods. Intuitively, while this may be conceivable for the
quadrupole dynamo mode, it is hardly possible for the dominant dipole
mode due to the strong magnetic link between the hemispheres. Hence,
for the beat to be associated with a significant amplitude modulation
some kind of nonlinearity is needed in the model, coupling the modes
and allowing the beat in the quadrupole mode to imprint on the dipole
mode. As the quadrupole term is responsible for hemispheric asymmetry
in the large-scale magnetic field, its role is supported by the fact
that the Gleissberg oscillation has been found to be associated with
hemispheric asymmetry patterns in a number of studies
\citep{FDE2007:Gleissberg,Feynman+Ruzmaikin}.

Despite its attractive features it is important to realize that the
explanation of the Gleissberg oscillation and its time variation
proposed here is not unique.  A number of other explanations for the
oscillation have been suggested \citep{Ruzmaikin+Feynman, Biswas:SSR,
Karak:LRSP}, even though the possibility of their regular period
variation has not been explored to date. In particular, the mechanism
proposed in \cite{Pipin1999:Gleissberg}, relying on magnetic feedback
on the differential rotation shows some parallels to our proposal.
Another parallel is the proposal that a beat between the dipole mode
and the (unstable or stochastically excited) quadrupole mode is
responsible for longer periodicities related to hemispheric
asymmetries \citep{Kleeorin_Ruzmaikin, Schussler:beat}.

\subsection{Odd--even alternation}

The other main element of the prediction method applied here, the
systematic odd--even alternation does not require new hypotheses as
such alternation, persisting for long periods of time, is regularly
seen in many nonlinear dynamo models \citep{Charb2005, Charb2007,
Charbonneau:LRSP2020}.

The origin of this behaviour is {\revone readily understood in terms
of a nonlinear solar dynamo} \citep{Durney:evenodd,
Charbonneau:evenodd, Thibeault2023}. For a relatively broad class of
nonlinearities, dynamo models above a second (not necessarily very
high) critical dynamo number may undergo a Hopf bifurcation with
period doubling. Even in the absence of an unstable period-2 mode, the
oscillatory character of the return to a stable base period can induce
alternating behaviour in the presence of stochastic forcing.

The bad news is that in stochastically perturbed models the length of
persistent alternating sequences is unpredictable, following a power
law distribution. There is no known way to tell in advance when such a
sequence will end. This constitutes the main limitation of our method,
not reflected in the formal error range: there is no guarantee that
the ongoing persistent sequence of odd--even alternation will not
suddenly end due to stochastic fluctuations like rogue active regions
\citep{Nagy_rogue, Nagy_algebraic2}.

{\revone
A time-honoured alternative explanation for cycle alternation is the
presence of a relic magnetic field in the deep solar interior that
adds to or reduces the amplitude of magnetic cycles, depending on
their polarity \citep{Sonett1982}. Evidence for this has been claimed
on the basis of hemispheric asymmetries \citep{Mursula2023}. As in this
case no phase jumps are expected in the alternation, this eventuality
would actually reduce the uncertainty in our prediction.
}

\section{Conclusion}

In this paper a new attempt was made at reproducing and predicting the
series of solar cycle amplitudes by a simple model that takes into
account the variable time scale of the Gleissberg oscillation and the
absence of clear evidence for odd-even alternation prior to SC9.
Specifically, it was demonstrated (Fig.~\ref{fig:Smax_forec_12221})
that the Gleissberg oscillation can be quite satisfactorily modelled
as a sinusoidal variation of constant amplitude with a period
increasing linearly with time. 

Subtracting this model from the actual cycle amplitudes, a clear
even--odd alternating pattern is discerned in the time series of the
residuals since SC9. The only exception to the rule is SC22, and for
cycle amplitudes measured in terms of integrated cycle numbers even
that exception is absent (Fig.~\ref{fig:sumS_forec_121}). For this
period of time, the mean value of the residuals for odd-numbered
cycles was shown to exceed the value for even-numbered cycles by more
than $4\sigma$, providing the clearest evidence yet for a persistent
odd--even--odd alternation in cycle amplitudes. 

Random deviations from these means are less than half the standard
deviation of the raw cycle amplitude time series for the same period,
which allows to use these regularities for solar cycle prediction with
substantially better confidence than the simple climatological
average. Our predictions (Fig.~\ref{fig:Smax_forec_121}) for the
amplitudes of SC25, SC26 and SC27 are $155.8 \pm 20.7$, $96.9 \pm
25.1$ and $140.8 \pm 20.7$, respectively. This would suggest that SC26
will be even lower than SC24 was, making it the weakest cycle since
the Dalton Minimum.

Our prediction differs from the recent forecast by \cite{Luo+Tan} due
to the inclusion of the odd-even alternation and a time-varying
Gleissberg period. Predicted cycle amplitudes are found to be robust
against the addition or omission of some data points from the input
set and the method correctly hindcasts SC23 and SC24. This robustness
also implies that our forecasts for SC26 and SC27 are not much
affected even if SC25 were to prove to be a negative fluctuation
deviating by $\sim 1\sigma$ from the rule.

A tentative explanation was also suggested for the increasing period
of the Gleissberg oscillation in terms of an inter-hemispheric
relaxation following the Maunder Minimom or the entire Sp\"orer event.
While the viability of this mechanism still needs to be confirmed by
detailed modelling and alternative explanations are also possible, it
serves to illustrate that the empirically found robust regularity may
potentially also be placed on solid physical grounds.

\bibliography{evenodd}

\begin{acks}
Source of input data: WDC-SILSO, Royal Observatory of
Belgium, Brussels
\end{acks}

\begin{fundinginformation}
This research was funded by the European Union's Horizon 2020
research and innovation framework programme under grant agreement No.
955620, SWATNET.
\end{fundinginformation}

\begin{dataavailability}
The main data resulting from this study are quoted
in Table~1 of the paper and in the text. Further raw data supporting
the conclusions of this article will be made available by the author
on request.
\end{dataavailability}

\end{document}